\documentclass[journal]{IEEEtran}

\usepackage{graphicx}
\usepackage{amsmath,amssymb,amsfonts}
\usepackage[hidelinks]{hyperref}
\usepackage{enumitem}
\usepackage{xcolor}
\usepackage{booktabs}
\usepackage{colortbl}
\usepackage{float}
\usepackage{placeins}
\usepackage[ruled,vlined,linesnumbered]{algorithm2e}

\usepackage{soul}
\sethlcolor{yellow}

\usepackage{svg}
\usepackage{scalerel}
\usepackage{tikz}
\usetikzlibrary{positioning,calc,arrows.meta}
\usepackage{soul}
\sethlcolor{yellow}

\usepackage{etoolbox}
\makeatletter
\pretocmd\@bibitem{\csname keycolor#1\endcsname}{}{\fail}
\newcommand\citecolor[3][1]{\@namedef{keycolor#3}{\hspace*{-\labelwidth}\hspace*{-\labelsep}{\color{#2}\rule[-0.3em]{\dimexpr\linewidth+\labelwidth+\labelsep\relax}{#1\baselineskip}}\vspace*{\itemsep}\vspace*{-#1\baselineskip}}}
\makeatother

\usetikzlibrary{svg.path,arrows.meta,positioning,fit,backgrounds}
\definecolor{orcidlogocol}{HTML}{A6CE39}
\tikzset{
  orcidlogo/.pic={
    \fill[orcidlogocol] svg{M256,128c0,70.7-57.3,128-128,128C57.3,256,0,198.7,0,128C0,57.3,57.3,0,128,0C198.7,0,256,57.3,256,128z};
    \fill[white] svg{M86.3,186.2H70.9V79.1h15.4v48.4V186.2z}
                 svg{M108.9,79.1h41.6c39.6,0,57,28.3,57,53.6c0,27.5-21.5,53.6-56.8,53.6h-41.8V79.1z M124.3,172.4h24.5c34.9,0,42.9-26.5,42.9-39.7c0-21.5-13.7-39.7-43.7-39.7h-23.7V172.4z}
                 svg{M88.7,56.8c0,5.5-4.5,10.1-10.1,10.1c-5.6,0-10.1-4.6-10.1-10.1c0-5.6,4.5-10.1,10.1-10.1C84.2,46.7,88.7,51.3,88.7,56.8z};
  }
}
\newcommand\orcidicon[1]{\href{https://orcid.org/#1}{\mbox{\scalerel*{
\begin{tikzpicture}[yscale=-1,transform shape]
\pic{orcidlogo};
\end{tikzpicture}
}{|}}}}

\graphicspath{{./}{figures/}{fig/}}
\begin{document}

\title{{Disaggregating Behind-the-Meter Multi-Component Assets Using a Modified Depthwise-Separable TCN with Physics-Constrained Net-Balance Projection}}
\author{Md~Fazley~Rafy$^{\textsuperscript{\orcidicon{0000-0003-3057-9546}}}$\,,~\IEEEmembership{Graduate Student Member, IEEE},
~Anurag~K.~Srivastava$^{\textsuperscript{\orcidicon{0000-0003-3518-8018}}}$\,,~\IEEEmembership{Fellow,~IEEE}
\thanks{Authors are with the Lane Department of Computer Science and Electrical Engineering, West Virginia University, Morgantown, WV, USA, 26505. Authors would like to acknowledge partial support from US Department of Energy (DOE) and Appalachian Regional Commission (ARC) ARISE.}}

\maketitle


\begin{abstract}
Power distribution feeders increasingly host rooftop photovoltaic (PV) generation, electric-vehicle (EV), and battery storage operating behind-the-meter (BTM) whereas the utility can measure only their aggregate effect at a single net meter. This paper disaggregates 15-minute residential net-meter measurements into five BTM components, namely PV generation, thermal load, nonthermal load, EV, and signed battery power. A modified depthwise-separable temporal convolutional network (DS-TCN) estimates the continuous components from deployment-available inputs, a physics-constrained net-balance projection improves consistency between the estimated components and the observed meter, and an activity-aware EV estimator recovers sparse charging events through detection followed by conditional rate regression. Evaluation uses five building-level folds and three seeds with paired confidence intervals, so every reported comparison is supported by repeated trials on entirely unseen buildings. On the Austin dataset, the proposed estimator maintains competitive component-level accuracy while reducing net-reconstruction error by 43.8\% on the five-component setting and 56.3\% on the measured-meter setting. A zero-shot New York evaluation, in which no external label influences any fitted quantity, lowers mean component error by 12.3\% and net-reconstruction error by 64.7\%, indicating that the gains persist under regional distribution shift.
\end{abstract}


\section{Introduction}\label{sec:introduction}

\IEEEPARstart{T}{he} rapid integration of distributed energy resources (DERs) at the grid edge is reshaping the operation of power distribution systems, with rooftop photovoltaic (PV) units, electric vehicles (EVs), smart thermostatic loads, and battery storage projected to contribute a substantial share of the system peak \cite{palmintier2016path,ieee1547,srivastava2024distribution}. Most of these resources are installed behind the meter (BTM) at residential and commercial buildings, so the only signal available typically to the utility is the net power exchange \cite{srivastava2024distribution,kaur2016net}. This restricted observability degrades net-load forecasting accuracy in high-penetration feeders \cite{kaur2016net,yan2021frequency}, complicates hosting-capacity assessment and voltage regulation \cite{palmintier2016path}, weakens short-term distributed PV power prediction \cite{dou2025adaptive, qin2023geometric}, and impacts restoration functions such as cold-load pickup estimation that depend on accurate knowledge of aggregated BTM resources \cite{menazzi2023enabling}. Universal submetering would resolve the ambiguity, but its cost, privacy implications, and scalability barriers make software-based disaggregation of existing net-meter measurements the practical alternative \cite{srivastava2024distribution,saeedi2021adaptive}. The disaggregation of a residential net meter into its BTM constituents is, however, substantially more difficult than conventional appliance-level non-intrusive load monitoring (NILM) \cite{schirmer2023nonintrusive}. At every metering interval, one signed measurement must be decomposed into PV generation, space-conditioning (thermal) load, other native (nonthermal) load, EV charging, and battery charging or discharging, which constitutes a single algebraic constraint on five unknowns and is therefore fundamentally underdetermined \cite{wytock2014contextually,chen2022dataefficient}. Classical NILM assumptions of purely consumptive, finite-state appliances are violated because generation and battery discharge enter the meter with negative signs, storage is stateful across time, and EV charging is active in only a small fraction of intervals \cite{chen2022dataefficient, munshi2019unsupervised}. Moreover, an expressive learning model can reproduce the meter through many incorrect decompositions, and a power-balance training penalty can be minimized by equal and opposite component errors. So an apparently accurate meter reconstruction may conceal inaccurate resource estimates \cite{wytock2014contextually, huang2023applications}.

A few others have addressed parts of this problem. Deep recurrent, convolutional, and sequence-to-point architectures have advanced appliance-level NILM \cite{kelly2015neural, d2019transfer,schirmer2023nonintrusive}, and long short-term memory networks have been applied broadly to residential load modeling \cite{kong2017short}. For BTM solar, black-box disaggregation based on weather--solar relationships \cite{chen2017sundance}, data-driven game-theoretic separation \cite{bu2020datadriven}, community-level joint estimation \cite{kabir2021joint}, adaptive machine-learning load/PV disaggregation \cite{saeedi2021adaptive}, and spatiotemporal deep models for inverter-based solar \cite{qin2023geometric,dou2025adaptive} have been reported. Joint PV and battery separation has been treated with a hidden-battery model evaluated on simulated storage \cite{cheung2020battery} and with contextually supervised source separation combined with a building smart-battery simulation has been analyzed \cite{wang2022joint}. Data-efficient unsupervised disaggregation using one measured PV proxy and synthetic physical proxies has also been demonstrated \cite{chen2022dataefficient}. In parallel, physics-informed learning has established that governing structure can be imposed on neural models through input features, parameterization, or residual penalties \cite{raissi2019physics,karniadakis2021physics}, with growing adoption in power-system applications \cite{huang2023applications}. 
{False data injection attacks and defense strategies have been reviewed} \cite{liang2017fdi}{, while mitigating smart meter asynchrony using low-rank matrix recovery has been proposed in the literature} \cite{yuan2021asynchrony}{. However, these studies address the reliability of the input measurements, whereas the present work evaluates component disaggregation using complete daily records after preprocessing and temporal alignment.}

\begin{table*}[t]
\caption{{Taxonomy of representative BTM disaggregation approaches and their scope relative to the present five-component formulation.}}
\label{tab:taxonomy}
\centering
\scriptsize
\setlength{\tabcolsep}{3.0pt}
\renewcommand{\arraystretch}{1.07}
\begin{tabular}{p{1.5cm}p{3.0cm}p{3.0cm}p{3.2cm}p{5.0cm}}
\toprule
\textbf{Study} & \textbf{Method class} & \textbf{Components} & \textbf{Physical/context information} & \textbf{Scope relative to this work}\\
\midrule
\cite{chen2017sundance} & Weather--solar black-box separation & PV + native load & Weather/solar context & Two-component PV-focused separation.\\
\cite{saeedi2021adaptive} & Observability-adaptive machine learning & PV + load & Data-observability-dependent estimator selection & Two-component load/PV estimation with estimator switching.\\
\cite{cheung2020battery} & Hidden-battery solar disaggregation & PV + storage interaction & Storage model; simulated dispatch & Storage-aware PV separation without EV or thermal/nonthermal decomposition.\\
\cite{wang2022joint} & Contextually supervised source separation & PV + battery & Source-separation structure; simulated smart battery & Joint PV/storage separation.\\
\cite{chen2022dataefficient} & Data-efficient unsupervised disaggregation & Load/PV/storage-related sources & Measured PV proxy and synthetic physical proxies & Reduced-submeter formulation for a smaller source set.\\
\textbf{This work} & DS-TCN + activity-aware EV estimator + net-balance projection & PV, thermal, nonthermal, EV, battery & Solar/temperature context, net meter balance, storage label constraints & Five heterogeneous components from one net meter with unseen-building and zero-shot regional evaluation.\\
\bottomrule
\end{tabular}
\end{table*}

Despite this progress, three gaps remain. First, existing BTM studies separate at most two or three resources, typically load, PV, and sometimes storage \cite{cheung2020battery,wang2022joint,chen2022dataefficient, saeedi2021adaptive}, whereas no unified formulation has been reported in which PV, thermal load, non-thermal load, sparse EV charging, and signed battery power are recovered simultaneously from a single residential meter under a strict unseen-building evaluation. Second, if physics is used, it is commonly injected as a single aggregate balance penalty, whose susceptibility to error cancellation has not been quantified. So, a diagnostic that separates component accuracy from meter consistency is missing from the literature \cite{wytock2014contextually,huang2023applications}. Third, the extreme sparsity of residential EV charging causes all-sample regression losses to reward the trivial zero predictor \cite{munshi2019unsupervised}, and reported EV metrics rarely distinguish event recovery from background regression. Hence, cross-regional zero-shot evidence for EV disaggregation is likewise scarce. {Table~}{\ref{tab:taxonomy}}{ demonstrates that extending BTM disaggregation beyond two or three sources is not simply a larger-output regression problem. The present formulation combines nonnegative generation and demand, sparse charging events, and signed stateful storage within the underdetermined meter equation (Eq.} \eqref{eq:balance}{).}

{Building on the BTM PV estimation study in }{\cite{rafy2025adaptive}}{, this paper therefore introduces a unified estimator in which a modified temporal-convolution sequence estimator is paired with a dedicated sparse-EV estimator and an explicit net-balance correction. In }{\cite{rafy2025adaptive}}{, adaptation referred to estimator switching when PV data observability changed. Here, the same deployment-available feature set is assumed for every building, so the methodological focus is multi-component identifiability and transfer to unseen buildings and regions rather than online estimator switching. This paper makes the following contributions.}

\begin{itemize}[leftmargin=*]
\item {Developed an integrated five-component behind-the-meter disaggregation framework that jointly estimates PV generation, thermal load, nonthermal load, EV charging, and signed battery power from a single residential net-meter measurement.}

\item {Introduced a cancellation-ratio diagnostic that quantifies when low net-reconstruction error is produced by compensating component errors, thereby explicitly separating component-level accuracy from aggregate meter consistency in multi-component BTM disaggregation.}
\item {Established robust unseen-building and cross-regional validation through five building-level folds, three independent seeds, paired whole-building bootstrap confidence intervals, a measured-meter track excluding synthetic battery quantities, and a fully frozen zero-shot New York evaluation.}
\end{itemize}

The remainder of this paper is organized as follows. Section~\ref{sec:method} presents the problem formulation, the datasets and input construction, and the proposed framework. Section~\ref{sec:design} describes the experimental design. Section~\ref{sec:results} analyzes the results, and Section~\ref{sec:conclusion} concludes the paper.

\begin{figure*}[t]
\centering
\includegraphics[width=0.97\textwidth]{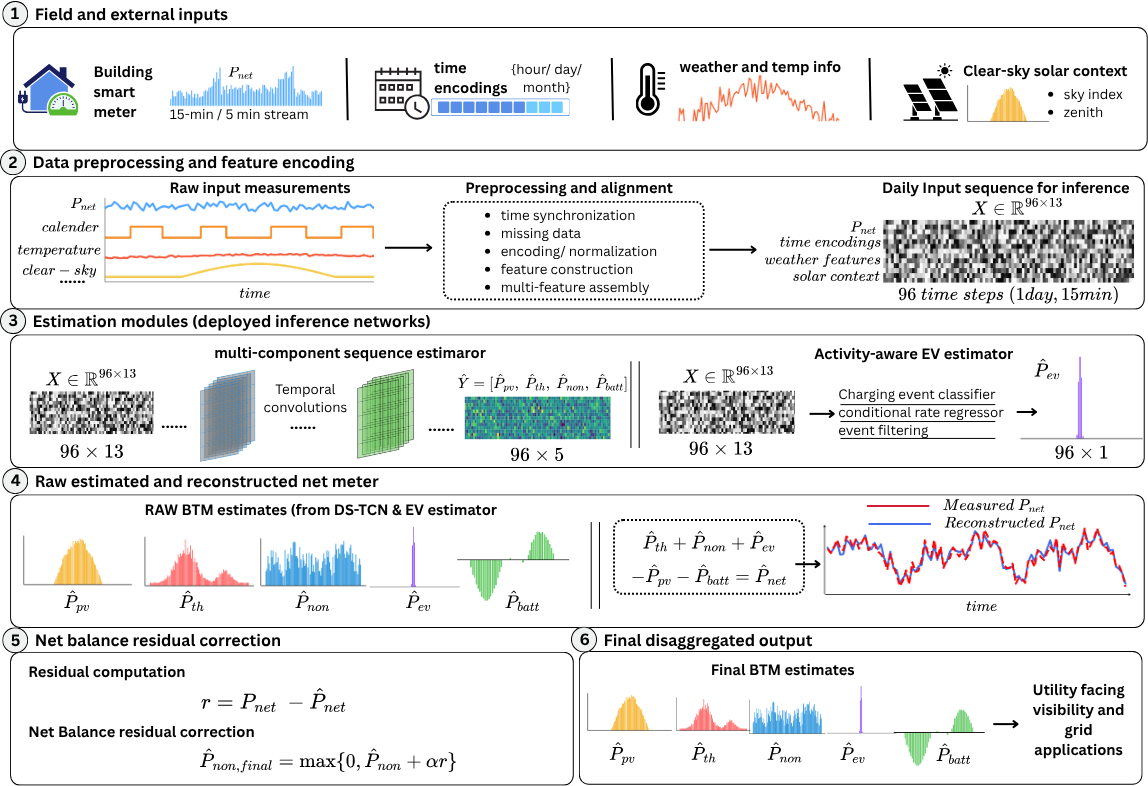}
\caption{{Sequential workflow for Multi-Component Behind-the-Meter Disaggregation}}
\label{fig:framework}
\end{figure*}

\section{Proposed Methodology}\label{sec:method}

\subsection{Problem Formulation}\label{sec:problem}

For building $h$ and 15-minute interval $t$, the measured net-meter power is modeled as the signed superposition of the five BTM components, extended from the consistent version of the BTM balance formulations adopted for load/PV/storage separation in
\cite{wang2022joint,chen2022dataefficient} and restructured in Eq. \eqref{eq:balance}.
\begin{equation}
p_{net}(t)=p_{th}(t)+p_{non}(t)+p_{ev}(t)-p_{pv}(t)-p_{batt}(t)
\label{eq:balance}
\end{equation}
In Eq. \eqref{eq:balance}, all terms are in kW; $p_{pv}$, $p_{th}$, $p_{non}$, and $p_{ev}$ are
nonnegative, and the battery power is signed such that $p_{batt}>0$ denotes discharge, which lowers the meter, and $p_{batt}<0$ denotes charge. So the disaggregation target vector at each interval is $y(t)$ in Eq. \eqref{eq:target}.
\begin{equation}
\mathbf{y}(t)=
[p_{pv}(t),\,p_{th}(t),\,p_{non}(t),\,p_{ev}(t),\,p_{batt}(t)]^\top
\label{eq:target}
\end{equation}
Equation~\eqref{eq:balance} supplies a single constraint for five unknowns, so the inverse problem is underdetermined and admits infinitely many meter-consistent decompositions \cite{wytock2014contextually, chen2022dataefficient}.
Identifiability is improved by exploiting the distinct physical structure of each resource.

{At inference, the core model input contains 13 numerical channels: net power; sine/cosine encodings of hour of day, day of year, and day of week; a weekend indicator; normalized clear-sky irradiance; cosine of solar zenith; archived outdoor temperature; and cooling/heating degree-hours. These quantities are available from the meter record, timestamp, site coordinates, and a public weather archive. No measured component output or quantity derived from a component target enters the model for any building. The intended use is retrospective daily-batch utility analytics after the 96 samples of a day are available, so the sequence model is noncausal by design (Section~}\ref{sec:framework}{) and exploits both lag and lead context.}

\subsection{Datasets and Input Construction}\label{sec:data}

\subsubsection{Primary Austin Dataset}
Fifteen-minute records of 25 Austin buildings are obtained from the Pecan Street Dataport \cite{pecanstreet}. Timestamps are converted to a regular local-time grid, duplicate building/timestamp rows are removed, and rows missing a core channel or violating the physical sign conventions are discarded. Only complete local days of 96 samples are retained. Thermal load is constructed as the sum of the available air-conditioning, furnace, and electric-heating channels, consistent with the space-conditioning definition of thermostatically driven demand \cite{mortensen1988comparison}.

{Generalization is measured on entirely unseen buildings using five building-level folds. In each fold, the 25 buildings are partitioned into 15 training, five validation, and five test buildings, so that every building is held out exactly once per seed, enabling evaluation on unseen buildingholds} \cite{d2019transfer}{. Each fold is repeated with three seeds, giving fifteen fold--seed fits per model. All scaling statistics, model parameters, decision thresholds, and projection coefficients are obtained within each fold from its training and validation buildings only.}

\subsubsection{External New York Dataset}
The New York dataset contains 25 buildings, of which five exhibit meaningful EV activity: $\{27,1222,3000,5679,9053\}$. All five have simultaneous grid and EV measurements, yielding 913 complete daily sequences. Four buildings $\{27,1222,3000,5679\}$ additionally contain simultaneous PV and thermal measurements, yielding 503 complete days for the multi-component evaluation. {For the five-component track, the original self-consumption virtual-battery construction is applied to two PV-equipped buildings in this subset selected to provide sufficient daytime PV availability for storage dispatch.} New York is used strictly as a zero-shot external test set. No New York label is used for model fitting, feature scaling, EV threshold selection, minimum-event-duration selection, or projection tuning. {Each frozen Austin fit is evaluated on the external dataset, so the New York results are likewise reported over fifteen fits.}

\subsubsection{Weather and Solar-Geometry Channels}
Hourly 2-m air temperature for Austin is obtained from the ERA5 reanalysis archive through the Open-Meteo historical interface and interpolated to the 15-minute load timestamps \cite{hersbach2020era5,openmeteo}. The solar zenith angle $z(t)$ is computed from timestamp and site coordinates using standard solar-position relations \cite{reno2012global,holmgren2018pvlib}. Clear-sky global horizontal irradiance is calculated using the Haurwitz model \cite{haurwitz1945insolation} with $G_{\mathrm{cs}}(t)=0$ otherwise from Eq. \eqref{eq:haurwitz}.
\begin{equation}
G_{\mathrm{cs}}(t)=1098\,\cos z(t)\,
\exp\!\left(\frac{-0.057}{\cos z(t)}\right),
\quad \cos z(t)>0,
\label{eq:haurwitz}
\end{equation}

{The resulting clear-sky irradiance profile is normalized to $[0,1]$ and supplied as a deterministic solar-context feature. Because it is computed only from timestamp and site coordinates, no measured irradiance, building PV measurement, or node-level irradiance sensor is required. Outdoor temperature is obtained from archived reanalysis data, so no building-side weather station is required.} Cooling and heating degree-hour channels are derived from the archived temperature as
\begin{equation}
d_{\mathrm{c}}(t)=\max\{T_{\mathrm{out}}(t)-T_{\mathrm{c}},0\},
\label{eq:degreehours}
\end{equation}
\begin{equation}
d_{\mathrm{h}}(t)=\max\{T_{\mathrm{h}}-T_{\mathrm{out}}(t),0\},
\label{eq:degreehours_2}
\end{equation}

where $T_{\mathrm{c}}$ and $T_{\mathrm{h}}$ are fixed cooling and heating balance temperatures. {For the New York evaluation, archived temperature and solar geometry are generated independently at the Ithaca-area coordinates using the same procedure, without refitting or recalibrating the Austin models.}

\subsubsection{Virtual-Battery Label Construction}
{Following storage-simulation practice in prior BTM studies} \cite{cheung2020battery,wang2022joint}{, the main five-component benchmark adds a causal virtual battery to 12 selected PV buildings. To assess whether storage recovery depends on a single dispatch pattern, an additional Austin experiment generates storage labels for the same buildings under three operating modes: PV self-consumption, TOU-style operation, and externally commanded dispatch. The latter two introduce storage behavior governed by time-dependent and externally scheduled operation rather than only local PV-following control.}

{All three cases use the same physical battery limits: 13.5~kWh nominal energy capacity, 5~kW power limit, 95\% charge/discharge efficiency, and 10--90\% SOC bounds. SOC is initialized at 50\% and propagated across consecutive complete days. Stored energy follows Eq. }\eqref{eq:soc}{with signed battery power $p_{\mathrm{batt}}=P_d-P_c$ and mutually exclusive charging and discharging with $\Delta t=0.25h$.}
\begin{equation}
E(t+1)=E(t)+
\left(\eta_c P_c(t)-\frac{P_d(t)}{\eta_d}\right)\Delta t
\label{eq:soc}
\end{equation}
{The five-component track uses the resulting synthetic meter and evaluates PV, thermal load, nonthermal load, EV charging, and battery power. The measured-meter track instead uses the original measured net meter and evaluates the four measured components, with no synthetic storage quantity for efficient validation of the proposed framework.}

\subsection{Proposed Framework}\label{sec:framework}

The proposed framework, summarized in Fig.~\ref{fig:framework}, {follows the deployment sequence shown in the figure: field and external inputs are aligned into the daily feature tensor, a modified DS-TCN produces the shared multi-component estimates, the activity-aware EV module recovers sparse charging events, and the reconstructed net meter is used to form a one-step physics-constrained residual correction. All architectural, threshold, and projection choices are made on validation buildings before any test or external evaluation.}

\subsubsection{Statistical Sequence Baselines}
{The standard Transformer maps the same}{$96\times13$}{ daily deployment tensor used by the DS-TCN to the component targets }{\cite{vaswani2017attention}}{. To make the EV comparison like-for-like, the weighted and two-head Transformer baselines receive the same 45-feature temporal-context representation used by the activity-aware EV estimator.  The two-head model predicts a charging indicator and conditional rate, while the weighted model up-weights active charging intervals. All models use the same cleaned targets, day construction, building folds, seeds, and validation-only model selection. Thus, the EV comparison controls the event-aware feature information while retaining a standard 13-channel Transformer as the general multi-component baseline }{\cite{kelly2015neural,zhang2018sequence,kong2017short}}{.}

\subsubsection{{Modified Depthwise-Separable TCN (DS-TCN)}}
{Following the residual dilated TCN formulation }{\cite{10198757}}{ and prior depthwise-separable TCN designs }{\cite{ma2021dstcn}}{, the sequence estimator is implemented as a modified DS-TCN for BTM disaggregation. A kernel-1 input projection maps the 13 channels to }{$C=64$}{ latent channels. Each of six blocks uses two residual sublayers. The first sublayer applies layer normalization, a noncausal same-padded SeparableConv1D with kernel size 5 and dilation }{$d\in\{1,2,4,8,16,32\}$}{, GELU activation, and dropout 0.15 before residual addition. The second applies layer normalization followed by a 128-unit dense channel-mixing layer, GELU, dropout 0.15, a 64-unit dense layer, and a second residual addition. A final 64-unit GELU context layer precedes the linear regression output. For the five-component setting, the estimator contains 133,253 trainable parameters. The dilation hierarchy spans short switching behavior through multi-hour diurnal context while preserving convolutional sequence processing.}

{The regression head outputs the standardized component vector at each 15-minute step and is inverse-transformed to kW after inference. PV, thermal, nonthermal, and EV estimates are constrained to be nonnegative. Battery estimates are clipped to} {$[-5,5]$} {kW, consistent with the fixed virtual-battery rating used to construct the benchmark; this post-processing rule is specified a priori and applied identically to all compared neural models. Additionally, solar geometry and temperature enter as deployment-available explanatory channels rather than target-derived constraints. For architecture benchmarking, the standalone five-output DS-TCN includes an EV output on the same target tensor as the Transformer baselines; the dedicated activity-aware EV estimator is evaluated separately against matched event-aware baselines in Section~}{\ref{sec:results}}{.}

\begin{figure}[htbp!]
    \centering
    \includegraphics[width=1\linewidth]{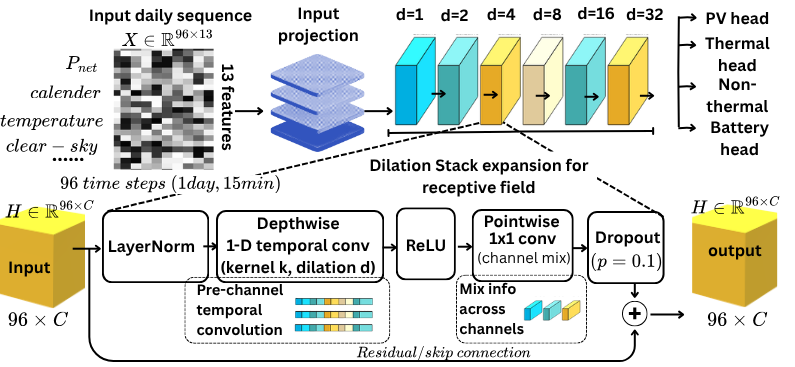}
    \caption{{Detailed Architecture of the Modified Depthwise-Separable TCN for BTM Disaggregation}}
    \label{fig:convmixer}
\end{figure}

\subsubsection{{Physics-Constrained Net-Balance Projection}}
{The component estimates are made consistent with the observed meter by a projection applied after the network output. The signed meter residual is}
\begingroup
\begin{align}
r(t)={}&p_{net}(t)-\big[
\widehat{p_{th}}+\widehat{p_{non}}+\widehat{p_{ev}}
-\widehat{p_{pv}}-\widehat{p_{batt}}\big]
\label{eq:residual_r}\\
\widehat{p_{non}}'(t)={}&
\max\{0,\widehat{p_{non}}(t)+\alpha\,r(t)\}
\label{eq:residual}
\end{align}
\endgroup
{The residual is assigned to the nonthermal component because it carries the highest variance and the weakest structural prior among the five components }{\cite{wytock2014contextually}}{, and the nonnegativity operator in Eq.~}{\eqref{eq:residual}}{ keeps the corrected estimate physically admissible. For every track--fold--seed fit, }{$\alpha$}{ is selected independently from }{$\{0,0.01,0.025,0.05,0.075,0.1,0.15,0.2,0.3,0.5,1.0\}$}{ by minimizing equal-building mean component MAE on the Austin validation buildings, with ties assigned to the smaller coefficient. The selected value is then frozen for the corresponding Austin test and New York evaluations. The resulting one-step correction improves meter reconciliation without forcing exact reconstruction or introducing test-time adaptation.}

\subsubsection{Activity-Aware EV Estimator}
Because EV charging is sparse, all-sample regression can favor near-zero predictions that reduce average error while missing charging events entirely, a known failure mode in BTM EV extraction \cite{munshi2019unsupervised}. {The EV task is therefore split into a scikit-learn histogram gradient-boosting classifier and a conditional histogram gradient-boosting regressor trained only on true }{$p_{ev}\geq1$}{~kW intervals. Both use 150 boosting iterations, 31 maximum leaf nodes, and }{$L_2=1$}{. Classifier and regressor learning rates are 0.08 and 0.06, respectively, and the regressor uses absolute-error loss. The classifier receives positive-class weight }{$w_+=\min(30,N_{\mathrm{inactive}}/N_{\mathrm{active}})$}{and its 45-feature input consists of the 13 deployment channels plus lag/lead, rise/fall features at 1, 2, 4, 8, and 12 intervals and centered rolling mean, standard deviation, and deviation-from-mean over 3, 5, 9, and 17 samples. Within each fold and seed, probability thresholds 0.05--0.95 and minimum event durations of 1--4 intervals are selected on validation buildings by macro interval }{$F_1$}{ and then frozen. Conditional EV power is constrained to the nonnegative range used in the estimator design, and no discrete charging-rate snapping is applied.}

{The resulting framework therefore separates two complementary functions: the DS-TCN and the net-balance projection provide the multi-component decomposition and meter reconciliation, while the activity-aware branch provides dedicated sparse-EV recovery. Each is evaluated against its own matched baselines in the component and charging-event analyses of Section~}{\ref{sec:results}}{, with every selection rule frozen before test and external evaluation.}

\section{Experimental Design}\label{sec:design}

\subsection{Training and Selection Protocol}
All neural models are trained with the Adam optimizer \cite{kingma2015adam} at an initial learning rate of $10^{-3}$, a batch size of 64, a maximum of 100 epochs, early stopping on the validation loss with patience 10 and best-weight restoration, and learning-rate reduction by a factor of 0.5 on a validation plateau.

{Each of the five building folds is repeated with seeds 42, 123 and 2026, giving fifteen fits per model per track. All models use identical cleaned targets, day construction, scaling rules, folds, and seeds, while the event-aware EV baselines additionally use the same engineered temporal-context features as the EV estimator, as described in Section} \ref{sec:framework}. {No test or external prediction is used here to select an architecture, EV threshold, event-duration rule, or projection coefficient.}
{GPU timing measurements used Python 3.9.23, TensorFlow 2.10.1, and Keras 2.10.0 on a Windows workstation with an Intel Core i9-11900 CPU, 32 GB RAM, and an NVIDIA Quadro RTX 4000 GPU (8 GB). The five-component DS-TCN contains 133,253 trainable parameters and approximately 0.60 MiB of saved network weights. For GPU-executed fits, median training time was 1.98 min for the DS-TCN and 0.99 min for the Transformer. Steady-state inference with batch size one required 4.25 ms and 2.19 ms per 96-step sequence, respectively.} 
{The estimator is designed for retrospective building-level utility analytics on complete 24-hour meter records. Each building-day is processed independently, so feeder topology, phase configuration, and feeder size do not change the model input dimension; additional buildings are handled as additional batch sequences. Because the inputs are the existing net-meter record, timestamp/site information, and archived weather, the workflow does not require new building submeters or localized irradiance sensors. The evaluation therefore targets scalable source disaggregation on quality-controlled daily records, while resilience to interrupted or asynchronous telemetry can be incorporated as a preprocessing extension.} {The evaluated framework requires complete daily sequences of 96 aligned samples containing the net meter measurements and required contextual inputs. It does not include a fallback estimator for periods when these inputs are unavailable. Consequently, estimation during simultaneous meter and weather data interruptions is not supported by the present evaluation.}

\subsection{{Evaluation Metrics and Uncertainty}}
For each component $j$ over $N$ flattened test samples, the MAE and root mean square error (RMSE) are
\begin{align}
\operatorname{MAE}_j&=\frac{1}{N}\sum_i
|y_{i,j}-\widehat y_{i,j}|\\
\operatorname{RMSE}_j&=\sqrt{\frac{1}{N}\sum_i
(y_{i,j}-\widehat y_{i,j})^2}
\end{align}
Net-reconstruction MAE applies the same metric between the measured meter and the signed reconstruction of Eq. \eqref{eq:balance}. To expose the cancellation behavior identified in Section~\ref{sec:problem}, a cancellation ratio is defined as
\begin{equation}
\operatorname{CR}=
\frac{\operatorname{MAE}_{\mathrm{net}}}
{\frac{1}{5}\sum_{j=1}^{5}\operatorname{MAE}_j}
\label{eq:cr}
\end{equation}
where a very small CR combined with a large mean component MAE indicates that signed component errors mutually cancel inside the balance equation rather than being individually accurate. {All component errors are reported as equal-building macro averages so that buildings with more complete days do not dominate, and each reported value is the mean over the fifteen fits. Differences between models are summarized by paired whole-building bootstrap confidence intervals with 10,000 replicates, computed on the same buildings and the same fits for both models.} EV results are reported under two activity definitions. Active-period MAE uses the legacy threshold $p_{ev}>0.05$~kW for continuity with the earlier result records, whereas charging-event precision, recall, and $F_1$ use $p_{ev}\ge1$~kW, matching the event model. Event-level reporting is essential for sparse components because all-sample averages are dominated by inactive intervals \cite{munshi2019unsupervised}.

\begin{table*}[htbp!]
\caption{{Austin five-component results on unseen test buildings. Equal-building
macro MAE in kW, averaged over five folds and three seeds. Best per column in
bold.}}
\label{tab:benchmark}
\centering
\setlength{\tabcolsep}{4.0pt}
\renewcommand{\arraystretch}{1.0}
\begin{tabular}{lccccccc}
\toprule
\textbf{Model} & \textbf{PV} & \textbf{Thermal} &
\textbf{Nonthermal} & \textbf{EV} & \textbf{Battery} &
\textbf{Net} & \textbf{Mean comp.}\\
\midrule
Transformer & 0.1560 & 0.2904 & 0.2578 & 0.0609 & 0.0985 & 0.1716 & 0.1727\\
Weighted Transformer & 0.1898 & 0.3064 & 0.2721 & 0.1208 & 0.1139 & 0.2418 & 0.2006\\
Two-head Transformer & 0.2398 & 0.3353 & 0.2897 & 0.0716 & 0.1559 & 0.3452 & 0.2185\\
{Modified DS-TCN} & 0.1534 & 0.2889 & 0.2585 & 0.0598 & \textbf{0.0941} & 0.1121 & 0.1710\\
\textbf{{DS-TCN + projection}} & \textbf{0.1534} & \textbf{0.2889} &
\textbf{0.2568} & \textbf{0.0598} & \textbf{0.0941} & \textbf{0.0965} &
\textbf{0.1706}\\
\bottomrule
\end{tabular}
\end{table*}

\begin{table}[htbp!]
\caption{{Austin measured-meter disaggregation results.}}
\label{tab:measured}
\centering
\setlength{\tabcolsep}{1.5pt}
\renewcommand{\arraystretch}{0.75}
\begin{tabular}{lccccc}
\toprule
\textbf{Model} & \textbf{PV} & \textbf{Thermal} & \textbf{Nonthermal} &
\textbf{Net} & \textbf{Mean comp.}\\
\midrule
Transformer & \textbf{0.1326} & 0.2756 & 0.2625 & 0.1443 & 0.1834\\
Weighted Transformer & 0.1429 & \textbf{0.2626} & 0.2581 & 0.1930 & 0.1873\\
Two-head Transformer & 0.1878 & 0.2959 & 0.2771 & 0.2737 & 0.2040\\
{Modified DS-TCN} & 0.1333 & 0.2671 & 0.2569 & 0.0853 & 0.1779\\
\textbf{{DS-TCN + projection}} & 0.1333 & 0.2671 & \textbf{0.2558} &
\textbf{0.0631} & \textbf{0.1776}\\
\bottomrule
\end{tabular}
\end{table}

\begin{figure}[htbp!]
\centering
\includegraphics[width=\columnwidth]{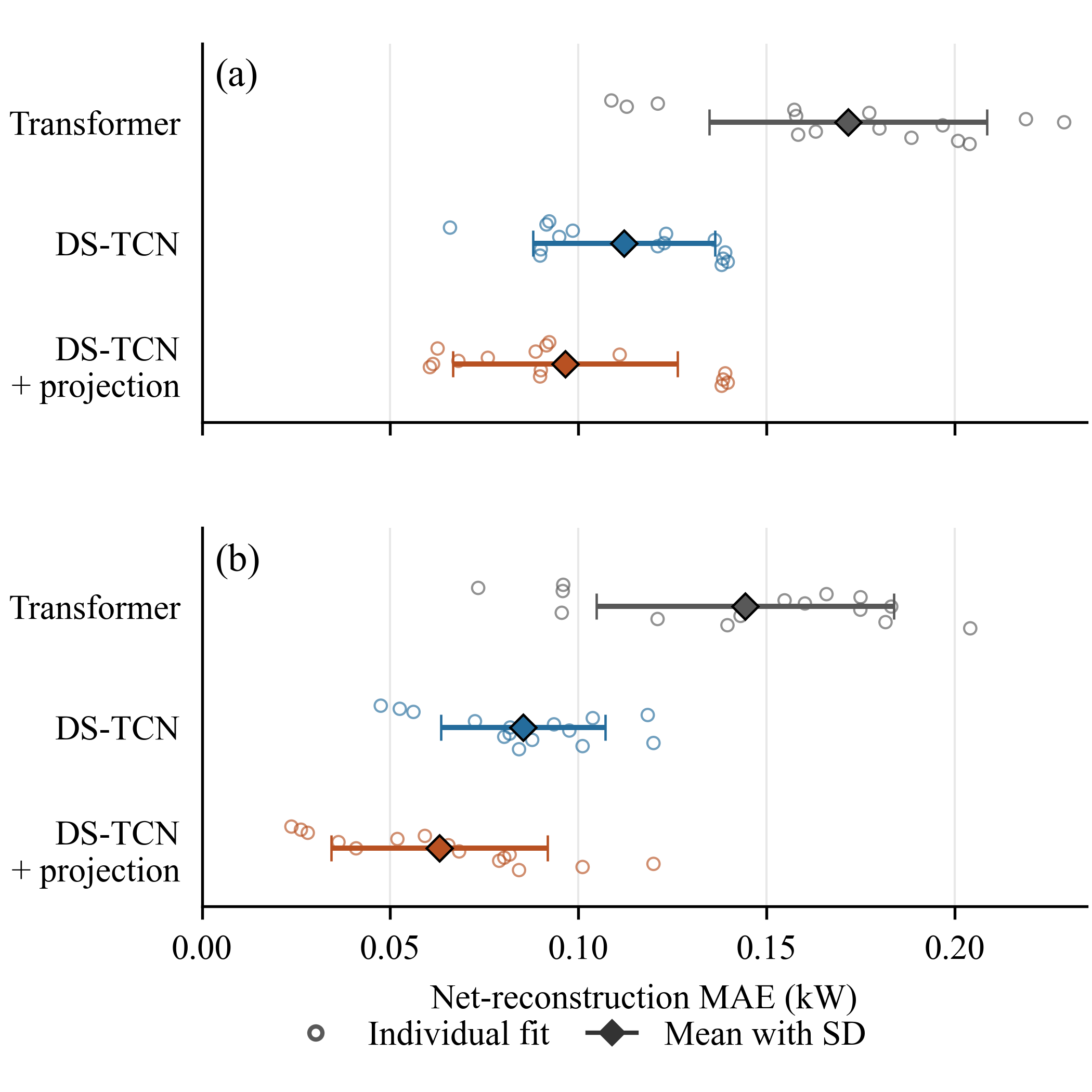}
\caption{{Net-reconstruction MAE for Transformer, DS-TCN, and DS-TCN + projection: (a) five-component track; (b) measured-meter track. Open circles are individual fits; diamonds and whiskers indicate mean and sample standard deviation.}}
\label{fig:net}
\end{figure}
\begin{table}[htbp!]
\caption{{Paired whole-building bootstrap comparisons of modified DS-TCN with projection minus Transformer.}}
\label{tab:paired}
\centering
\setlength{\tabcolsep}{3.0pt}
\renewcommand{\arraystretch}{1.08}
\begin{tabular}{llcc}
\toprule
\textbf{dataset} & \textbf{Metric} & \textbf{Difference} & \textbf{95\% CI}\\
\midrule
Austin, five comp. & Mean comp. MAE & $-0.0021$ & $[-0.0083,\;0.0047]$\\
Austin, five comp. & Net MAE & $-0.0752$ & $[-0.1025,\,-0.0531]$\\
Austin, measured & Mean comp. MAE & $-0.0057$ & $[-0.0127,\;0.0009]$\\
Austin, measured & Net MAE & $-0.0812$ & $[-0.1030,\,-0.0607]$\\
New York, measured & Mean comp. MAE & $-0.0295$ & $[-0.0798,\,-0.0007]$\\
New York, measured & Net MAE & $-0.2102$ & $[-0.3908,\,-0.0723]$\\
\bottomrule
\end{tabular}
\end{table}
\begin{table}[htbp!]
\caption{{Charging-event recovery on unseen Austin buildings and on the
zero-shot New York dataset, measured-meter track, over fifteen fits.}}
\label{tab:ev}
\centering
\setlength{\tabcolsep}{1.5pt}
\renewcommand{\arraystretch}{1.08}
\begin{tabular}{lccccc}
\toprule
& \multicolumn{3}{c}{\textbf{Austin}} & \multicolumn{2}{c}{\textbf{New York}}\\
\cmidrule(lr){2-4}\cmidrule(lr){5-6}
\textbf{Model} & \textbf{$F_1$} & \textbf{Sess. $F_1$} &
\textbf{Act. MAE} & \textbf{$F_1$} & \textbf{Act. MAE}\\
\midrule
Transformer & 0.0870 & 0.0460 & 2.9168 & 0.1133 & 4.0575\\
Single-stage EV & 0.0000 & 0.0000 & 3.2300 & 0.0000 & 4.4382\\
{Modified DS-TCN} & 0.4998 & 0.2628 & 2.1615 & 0.4759 & 2.9632\\
Weighted Transformer & 0.7212 & 0.5069 & \textbf{0.7620} & 0.5283 & \textbf{1.7985}\\
Two-head Transformer & \textbf{0.7238} & \textbf{0.5578} & 1.0502 & 0.5672 & 1.9163\\
\textbf{Activity-aware EV est.} & 0.6581 & 0.4797 & 1.0433 &
\textbf{0.6472} & 1.8372\\
\bottomrule
\end{tabular}
\end{table}

\begin{figure}[htbp!]
\centering
\includegraphics[width=\columnwidth]{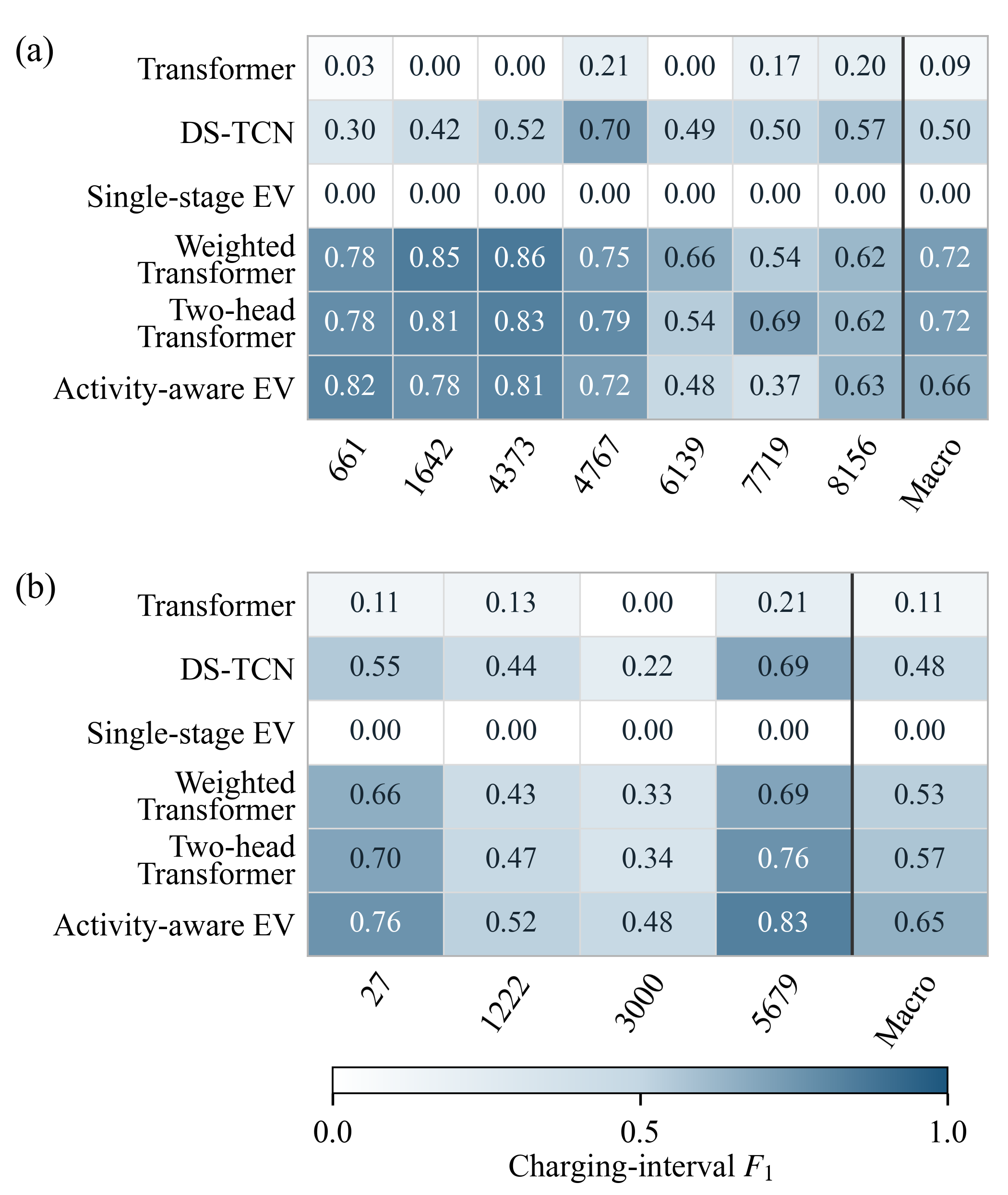}
\caption{{Per-building charging-interval }{$F_1$}{ on the
measured-meter track: (a) seven EV-active Austin buildings; (b) four fully labeled
New York buildings evaluated zero-shot. Macro columns reproduce the equal-building
scores in the EV comparison table.}}
\label{fig:ev}
\end{figure}

\begin{table*}[htbp!]
\caption{{Zero-shot New York results on the fully labeled buildings,
equal-building macro MAE in kW over fifteen frozen Austin fits.}}
\label{tab:external_full}
\centering
\renewcommand{\arraystretch}{1.08}
\setlength{\tabcolsep}{3.3pt}
\begin{tabular}{llccccccc}
\toprule
\textbf{Track} & \textbf{Model} & \textbf{PV} & \textbf{Thermal} &
\textbf{Nonthermal} & \textbf{EV} & \textbf{Battery} & \textbf{Net} &
\textbf{Mean comp.}\\
\midrule
Measured & Transformer & 0.2970 & 0.2333 & \textbf{0.2576} & 0.1711 & -- & 0.3249 & 0.2398\\
Measured & {Modified DS-TCN} & \textbf{0.2074} & \textbf{0.2050} & 0.2622 & \textbf{0.1590} & -- & 0.1459 & \textbf{0.2084}\\
Measured & \textbf{{DS-TCN + projection}} & \textbf{0.2074} & \textbf{0.2050} & 0.2695 & \textbf{0.1590} & -- & \textbf{0.1147} & 0.2102\\
\midrule
Five comp. & Transformer & 0.3422 & 0.2286 & \textbf{0.2723} & \textbf{0.1759} & 0.1473 & 0.3445 & 0.2333\\
Five comp. & {Modified DS-TCN} & \textbf{0.2600} & \textbf{0.1927} & 0.2714 & 0.1769 & \textbf{0.1389} & 0.1869 & \textbf{0.2080}\\
Five comp. & \textbf{{DS-TCN + projection}} & \textbf{0.2600} & \textbf{0.1927} & 0.2763 & 0.1769 & \textbf{0.1389} & \textbf{0.1677} & 0.2090\\
\bottomrule
\end{tabular}
\end{table*}
\begin{figure*}[htbp!]
\centering
\includegraphics[width=0.97\textwidth]{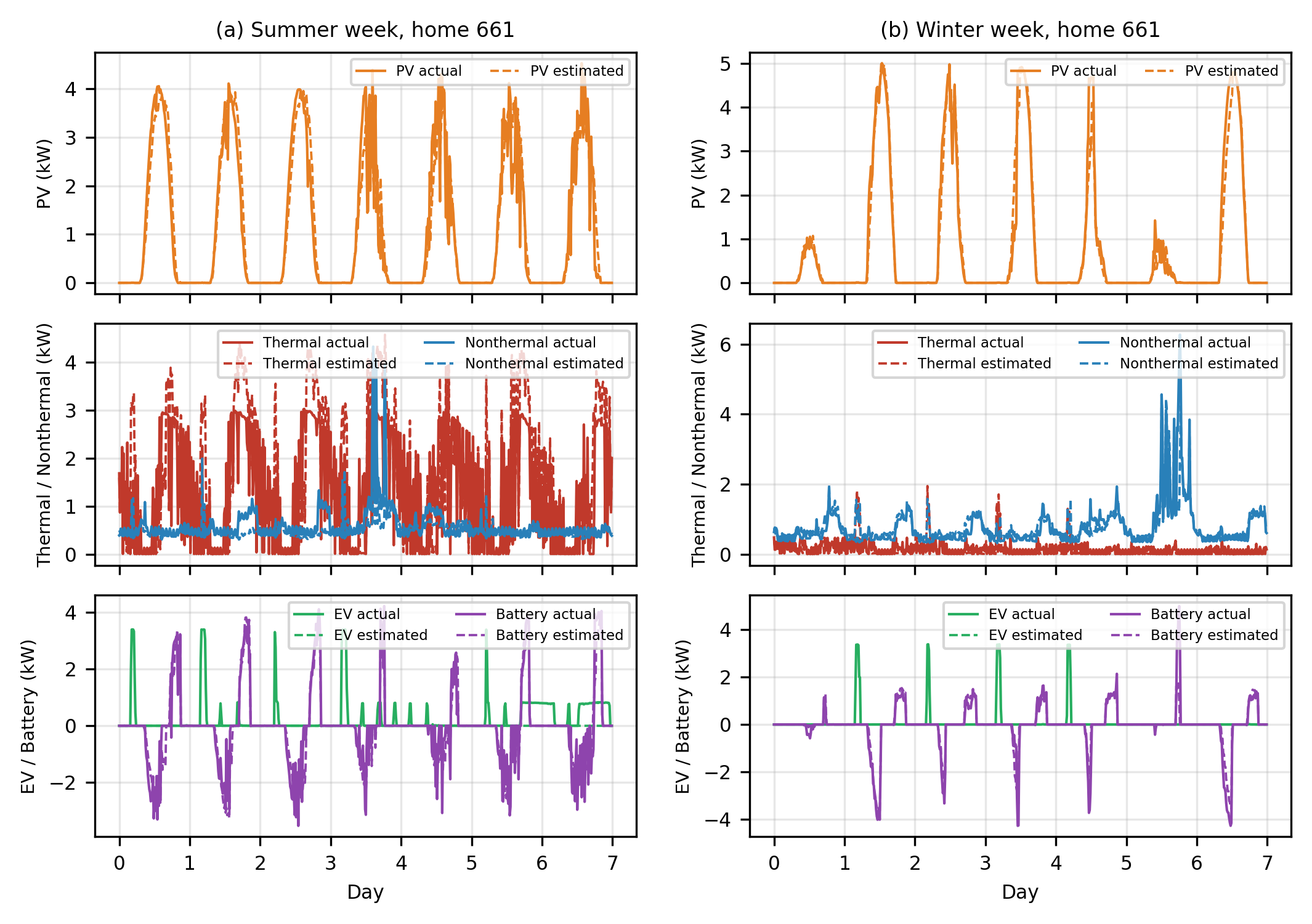}
\caption{{Measured and estimated component profiles over a summer week
and a winter week for an unseen Austin building. Solid lines are measured, dashed
lines are estimated.}}
\label{fig:weekly}
\end{figure*}
\section{Result Analysis}\label{sec:results}
{The Austin five-component results in Table~}{\ref{tab:benchmark}}{ show that the main advantage of the proposed framework is obtained without sacrificing the latent-component decomposition. The modified DS-TCN alone lowers net-reconstruction MAE by 34.7\% relative to the Transformer while slightly reducing the mean component MAE from 0.1727 to 0.1710~kW. Applying the one-step projection extends the net reduction to 43.8\% and yields the lowest mean component MAE, 0.1706~kW. The much larger change in net error than in component error indicates that the DS-TCN is primarily responsible for recovering the component profiles, whereas the projection acts as a targeted meter-consistency layer rather than a second disaggregation model. Table~}{\ref{tab:benchmark}}{ also exposes an important multi-task tradeoff: weighting or splitting the shared Transformer objective for sparse EV events improves event recovery later in Table~}{\ref{tab:ev}}{, but degrades the continuous components and overall reconstruction. This result supports the proposed separation of EV event recovery from the shared continuous-component estimator.}
{The measured-meter experiment in Table~}{\ref{tab:measured}}{ is a direct check that the observed gains are not created by the virtual-battery construction. With only measured components, the proposed estimator attains the lowest overall mean component MAE, 0.1776~kW, a 3.2\% reduction relative to the Transformer, while reducing net-reconstruction MAE by 56.3\%. The proposed model is not the minimum-error estimator for every individual channel though as the Transformer is marginally lower for PV and the weighted Transformer is lower for thermal. However, it provides the strongest joint operating point across the component average and the measured net balance. This distinction is important for utility-facing disaggregation, where an estimator must preserve several latent measurements simultaneously rather than optimize a single resource in isolation.}{The distribution of net-reconstruction errors in Fig.~}{\ref{fig:net}}{shows a consistent reduction across folds and seeds for the DS-TCN and a further reduction after projection on both Austin evaluation tracks. The paired whole-building intervals in Table~}{\ref{tab:paired}}{ also confirm that these reductions are statistically resolved, while the corresponding component-level differences remain comparatively modest.}
\subsection{Disaggregation Under PV-Dominant Operation}\label{sec:pv_dominant_operation}

{The estimator was evaluated under naturally occurring PV-dominant conditions to examine its performance when generation exceeds demand within an individual building. The analysis used 6,328 complete daily sequences from 19 PV-equipped Austin buildings, with each sequence containing 96 consecutive measurements at 15-minute intervals. Separate measured meter fits followed the same five building folds and three seeds, with activity-aware EV estimation applied before nonthermal projection. Daytime import and export were identified by positive and negative net power exceeding 0.05 kW in magnitude. Errors were averaged across the three seeds within each building and then equally across buildings. Import and export can occur at different times and seasons. Therefore, the evaluation included both an unmatched daytime comparison and a comparison matched within each building by calendar month and clock hour. Matching retained cells containing at least eight observations of each condition. Import and export errors were averaged separately within each cell, and both means received the same weight, equal to the smaller condition count. All 19 buildings satisfied the minimum total overlap weight of 96 intervals. Matching retained 100,332 of 165,800 import intervals and 122,638 of 130,810 export intervals. Because matching changes both the retained observations and their weights, differences between matched and unmatched MAEs should not be interpreted as changes in estimator performance.}
\begin{figure*}[t]
\centering
\includegraphics[width=0.90\textwidth]{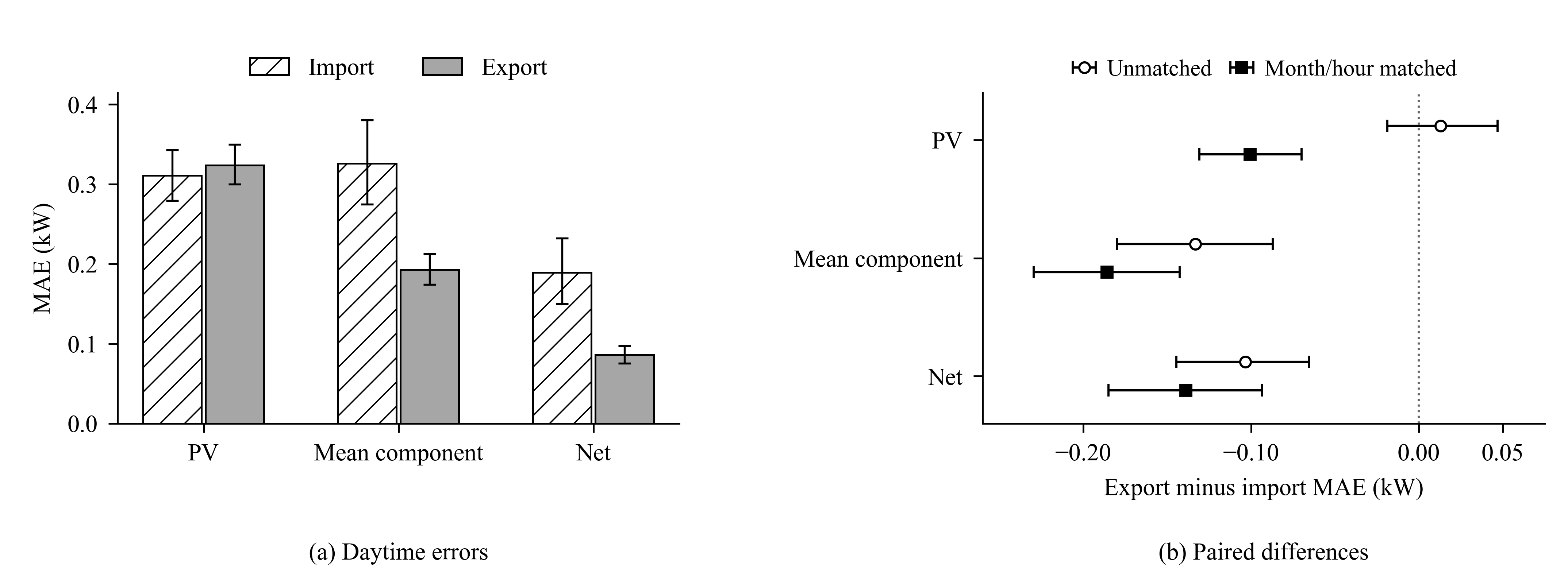}
\caption{{Observed import/export errors and paired differences across PV-equipped buildings}}
\label{fig:pv_dominance}
\end{figure*}
{In Figure}~\ref{fig:pv_dominance}, {Panel (a) shows that unmatched mean component MAE decreased from 0.326 kW during import to 0.193 kW during export, while net reconstruction MAE decreased from 0.189 to 0.086 kW. Absolute PV MAE remained similar at 0.311 and 0.324 kW, respectively, with no statistically significant difference. Normalized PV error decreased from 38.9\% to 14.6\%, using each building’s mean measured PV power within the corresponding condition as the denominator. After calendar matching, PV MAE was 0.435 kW during import and 0.334 kW during export, corresponding to a 23.1\% reduction. Panel (b) shows the paired differences, with a 95\% confidence interval indicating a PV MAE reduction between 0.070 and 0.131 kW. Whiskers in panel (a) represent confidence intervals for condition means, while those in panel (b) represent confidence intervals for paired differences. Both use 10,000 whole-building bootstrap replicates. Under observed daytime conditions, normalized PV error was lower during export, while absolute PV MAE was similar between import and export. After matching calendar conditions within each building, export observations exhibited lower absolute PV MAE. These findings characterize performance under observed PV-dominant operation rather than the effect of varying installed PV capacity.}

\subsection{{Battery-Policy Robustness Results}}\label{sec:battery_policy}
{The additional experiment evaluates the five-output DS-TCN under three distinct synthetic battery dispatch policies using the same five building folds and three seeds per policy. For each policy, the network weights, scalers, and projection coefficient are selected only from the corresponding Austin training and validation buildings and are frozen before evaluation on held-out buildings. Table~}\ref{tab:battery_policy}{ summarizes the within-policy DS-TCN results with projection. For this robustness experiment, battery MAE is intentionally evaluated only over the 12 battery-equipped buildings so that zero-storage buildings do not dilute storage-recovery error. Mean component and net MAE also retain equal-building averaging over all 25 buildings after seed averaging within each building. Accordingly, the battery MAE in Table~}\ref{tab:battery_policy}{ is a battery-equipped-building metric and is not directly comparable to the all-building battery MAE reported in Table~}\ref{tab:benchmark}{.}

\begin{table}[t]
\centering
\caption{{Battery-policy robustness results.}}
\label{tab:battery_policy}
\small
\setlength{\tabcolsep}{4.0pt}
\renewcommand{\arraystretch}{1.08}
\begin{tabular}{lccc}
\toprule
\textbf{Battery policy} & \textbf{Battery} & \textbf{Mean comp.} & \textbf{Net}\\
\midrule
PV self-consumption & 0.2791 & 0.1856 & 0.1027\\
Synthetic TOU & 0.0231 & 0.1530 & 0.1005\\
External command & 0.5260 & 0.2268 & 0.1618\\
\bottomrule
\end{tabular}
\end{table}

{The policy-specific results show that the DS-TCN recovers storage under all three operating regimes rather than relying on a single PV-following signature. The distinct battery, component, and net errors across self-consumption, TOU-following, and external-command dispatch also confirm that the expanded benchmark exposes the estimator to materially different storage behavior. Together with the measured-meter track, this experiment separates robustness to synthetic storage operating policy from the broader conclusions obtained using only measured components.}

\subsection{{Charging-Event Recovery}}
{The EV results identify sparsity handling, rather than a single network family, as the dominant design issue for charging recovery. Relative to the standard Transformer, the activity-aware estimator increases Austin charging-interval }{$F_1$}{ from 0.087 to 0.658 and reduces active-period MAE from 2.9168 to 1.0433~kW, a 64.2\% reduction. The weighted and two-head Transformers achieve the highest Austin event scores, showing that explicit event emphasis is beneficial in-distribution. However, Table~}{\ref{tab:benchmark}}{ shows that embedding that emphasis inside the shared multi-task network substantially degrades the other BTM components. The proposed architecture avoids this coupling by assigning EV recovery to a dedicated detector--regressor while leaving the DS-TCN continuous-component heads unchanged.}
{The cross-regional behavior provides the stronger finding. On the zero-shot New York dataset, the activity-aware estimator achieves the highest charging-interval }{$F_1$}{, 0.647, and Fig.~}{\ref{fig:ev}}{ shows that it is the highest-scoring method on each of the four fully labeled New York buildings. In contrast, the Austin-leading weighted and two-head Transformers fall to macro }{$F_1$}{ values of 0.528 and 0.567, respectively. The activity-aware estimator's New York active-period MAE is close to, although slightly above, the weighted Transformer, indicating that its principal transfer advantage is reliable event identification rather than uniformly superior charging-rate estimation. Taken together, these results support the use of a separate activity model when the objective is to preserve sparse-event detectability under building and regional distribution shift.}
\subsection{{Zero-Shot Regional Generalization}}
{The New York experiment tests whether the learned decomposition and the physics-based constraints retain value when climate, housing stock, and building behavior change without any refitting. Table~}{\ref{tab:external_full}}{ shows that the modified DS-TCN alone reduces measured-track mean component MAE from 0.2398 to 0.2084~kW, a 13.1\% improvement, and reduces net MAE by 55.1\%. Adding the frozen projection further lowers net MAE to 0.1147~kW, corresponding to a 64.7\% reduction relative to the Transformer, while the mean component MAE remains 12.3\% below the Transformer. The paired intervals in Table~}{\ref{tab:paired}}{ exclude zero for both external metrics, providing stronger evidence of component-level improvement under regional shift than on the Austin dataset.}
{The component pattern is also informative where PV exhibits the largest transfer gain, decreasing from 0.2970 to 0.2074~kW, or 30.2\%, while thermal MAE decreases by 12.1\%. These gains are consistent with the solar-geometry and temperature context retaining physical meaning across regions rather than relying only on Austin-specific load correlations. The projection produces an additional reduction in net error but increases the New York nonthermal error relative to the unprojected DS-TCN. Consequently, the external results distinguish the roles of the two stages: the DS-TCN provides the transferable component decomposition, whereas the projection remains effective as a meter-reconciliation mechanism. The same pattern persists on the five-component track, where the DS-TCN lowers mean component MAE by 10.8\% and the projected estimator lowers net MAE by 51.3\% relative to the Transformer.}
\subsection{{Daily and Weekly Behavior}}
{The weekly profiles in Fig.~}{\ref{fig:weekly}}{ provide a time-domain check of whether the aggregate error improvements correspond to physically recognizable component behavior. Across the summer and winter weeks, the estimated PV profile follows the measured diurnal envelope with negligible nighttime output, consistent with the solar-geometry inputs and nonnegative postprocessing. The thermal estimate follows the seasonal change in demand level, while the signed battery estimate tracks the dominant storage-label trajectory over the week. EV estimates remain event-like rather than being spread as low-amplitude background load. These behaviors show that the model preserves resource-specific temporal signatures rather than obtaining favorable aggregate metrics from diffuse predictions.}

\subsection{Component Accuracy Versus Net-Meter Consistency}
{The combined results establish that component accuracy and meter consistency are complementary rather than interchangeable objectives. On the Austin five-component track, the cancellation ratio of Eq.~}{\eqref{eq:cr}}{ is approximately 0.99 for the Transformer, 0.66 for the modified DS-TCN, and 0.57 after projection. The reduction occurs because net error decreases much faster than mean component error; therefore, the ratio is used here as a diagnostic of that separation rather than as a quantity to minimize. Unlike an opaque balance penalty that can redistribute errors across several latent outputs during training, the proposed correction is explicit. Here, only the weakly constrained nonthermal estimate is adjusted, the correction magnitude is controlled by a validation-frozen coefficient, and all other component estimates remain unchanged.}

{This interpretation is reinforced by the regional results. In Austin, the correction slightly improves the nonthermal and mean-component errors while substantially improving meter consistency. For New York dataset, it further improves meter consistency while modestly increasing nonthermal error relative to the unprojected DS-TCN. The projection therefore provides a controllable operating point for applications that require reconciliation with the measured meter, while the unprojected DS-TCN remains the stronger choice when the sole objective is minimum latent-component error under distribution shift. Therefore, the practical contribution here is not that one metric dominates every operating condition, but that the framework makes this tradeoff observable and controllable while maintaining strong component estimates.}

\section{Conclusions}\label{sec:conclusion}
{This work developed a multi-component behind-the-meter disaggregation framework for estimating PV generation, thermal load, nonthermal load, EV charging, and signed battery power from net-meter measurements. The framework combines a modified DS-TCN sequence estimator, a dedicated activity-aware EV estimator, and a validation-frozen physics-constrained net-balance projection. Across five building-level folds and three seeds, the DS-TCN with projection reduced net-reconstruction MAE by 43.8\% on the five-component track and by 56.3\% on the measured-meter track relative to the Transformer baseline. Under zero-shot regional transfer, measured-track mean component MAE decreased by 12.3\% and net-reconstruction MAE by 64.7\%, while the activity-aware EV estimator achieved the highest New York charging-event }{$F_1$}{, demonstrating that the principal gains persist beyond the Austin training population. The cancellation-ratio analysis further shows why component accuracy and meter consistency should be assessed jointly rather than inferred from one aggregate metric. The measured-meter evaluation further confirms that the principal findings persist without simulated storage quantities. {However, the reported performance applies to complete, aligned daily records and does not establish resilience to simultaneous loss of meter telemetry and weather inputs. Maintaining estimation during such interruptions would require additional data recovery or fallback mechanisms.} Future work will extend the same framework to measured building battery telemetry, broader utility area, and resilient preprocessing for incomplete or asynchronous meter/weather measurements, including simultaneous data-source interruptions.}

\bibliographystyle{IEEEtran}
\bibliography{ref}

\vspace{3mm}
\noindent
\begin{tabular}{@{}p{0.14\textwidth}@{}p{0.35\textwidth}@{}}
\raisebox{-\height}{\includegraphics[width=23mm]{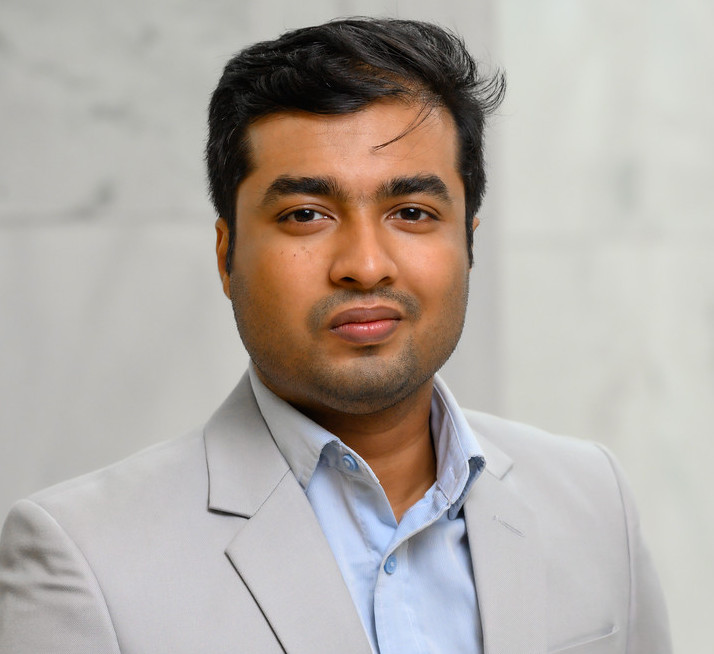}} & 
\textbf{Md Fazley Rafy} is currently pursuing a Ph.D. degree in Computer Science at West Virginia University, Morgantown, WV, USA. His work focuses on AI-enabled cyber-physical systems, intelligent control, and resilient operation of modern energy systems. He develops data-driven and physics-informed methods for monitoring, anomaly detection, distributed decision-making, state estimation, and grid-edge coordination, with applications to DER-rich power systems, energy storage, data centers, and critical infrastructure. His research combines machine learning, real-time simulation, hardware-in-the-loop testing, embedded and edge computing, and power-system modeling to develop practical and trustworthy solutions for autonomous and safety-critical systems.
\end{tabular}

\noindent
\begin{tabular}{@{}p{0.14\textwidth}@{}p{0.35\textwidth}@{}}
\raisebox{-\height}{\includegraphics[width=23mm]{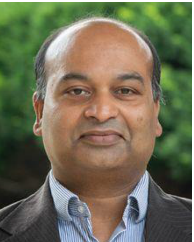}} & 
\textbf{Anurag K. Srivastava} is the Power Chair Professor with the Lane Department of Computer Science and Electrical Engineering Department, West Virginia University, Morgantown, WV. His research interests include data-driven algorithms for power system operation and control including resiliency analysis, and physics-aware AI-enabled solutions for the Power Grid.
\end{tabular}

\end{document}